\documentclass[12pt,a4paper]{article}
\usepackage[utf8]{inputenc}
\usepackage{amsmath,graphicx}
\usepackage{amssymb, amsxtra} 
\usepackage{blkarray}
\usepackage{mathtools}
\usepackage{yfonts}

\def\therefore{
\leavevmode
\lower0.1ex\hbox{$\bullet$}
\kern-0.2em\raise0.9ex\hbox{$\bullet$}
\kern-0.2em\lower0.2ex\hbox{$\bullet$}
\thinspace}

\title{Circulant mass matrices: decoupled quarks, Koide leptons}
\author{A. Kleppe\footnote{astri.kleppe@gmail.com}\\ SACT, Oslo}

\begin{document}
\maketitle

\begin{abstract}
In the search for the ``right'' quark mass matrices much attention has been directed to the democratic matrix, whose eigenvalue spectrum reflects the hierarchical fermion mass spectra. This matrix is an instance of a {\it circulant} matrix, and in this article we investigate certain features of such matrices. Concerning CP-violation, we find that when one of the quark mass matrices is circulant, the Jarlskog invariant $J_{CP}$ reduces to a function of the parameters of the other charge sector alone. 

For the leptons the situation is very different. In the charged lepton sector no CP-violation has been established, and for the neutrinos it is at most hinted at. Moreover, a circulant square-root mass matrix with a particular ratio of its parameters reproduces the Koide relation exactly. We therefore suggest two forms for the charged lepton mass matrix, both with a Koide underpinning, one of them circulant. 

We finally discuss the physical content of the Koide relation, and find that it can be formulated as a null condition in a (2+1)-dimensional Minkowski geometry on the space of square-root mass spectra. We find that it holds identically when the entries of the square-root mass matrix are spinor bilinears, suggesting that the Koide relation may reflect structure rather than tuning.\\
\end{abstract}

\section{Introduction}
A mass matrix ansatz is an attempt to answer the question of the mechanism behind the enigmatic mass spectra.
Constraints on the possible forms of quark mass matrices mainly come from the weak (Cabibbo-Kobayashi-Maskawa) mixing matrix $V_{CKM}$\cite{KM} and the mathematical tool provided by the Jarlskog invariant~\cite{Jarlskog}. There are matrices that pass through the needle's eye, like for example the Fritzsch matrix\cite{Fr,fri}. Because of the relationship between these matrices and the democratic matrices\cite{Koide,Fishbane}, and considering that the democratic matrix is an instance of circulant matrices, we here investigate what happens when one mass matrix is taken to be circulant. This continues our earlier study of CP-violation and quark mass matrices~\cite{Kleppe2025}.

\section{Flavour states and mass states}
A physical particle is identified by its charge, spin and mass. In the framework of the Standard Model the physical particles $\psi$ are mass eigenstates, as opposed to the flavour states $f$, that live in the weak basis where the fermions are endowed with mass.
The fermion mass term in the Lagrangian reads 
\begin{equation}
{\mathcal{L}}_{mass}=\bar{f}Mf+\bar{f'}M'f'
\end{equation}
where $M$ and $M'$ are the mass matrices, and $f,f'$ the corresponding flavour states with charge $Q$ and $Q-1$, respectively. An ansatz for the quark matrices is a suggestion for the form taken by the mass matrices $M$, $M'$ of the two charge sectors, both ``living'' in a weak flavour basis. In order to connect the flavour states to physical particles with well defined masses, we go from the common flavour basis to the two mass bases, by diagonalizing the mass matrices, \begin{equation}
{\mathcal{L}}_{mass}=\bar{f}Mf+\bar{f'}M'f'= \bar{f}U^{\dagger}UMU^{\dagger}Uf+\bar{f'}U'^{\dagger}U'M'U'^{\dagger}U'f'=
\bar{\psi}D\psi+\bar{\psi'}D'\psi'
\end{equation}
where $D=diag(m_1,m_2,m_3)$, $D'=diag(m'_1,m'_2,m'_3)$,    
and $U$, $U'$ are unitary $3 \times 3$ matrices, and $(m_1,m_2,m_3)$ and $(m'_1,m'_2,m'_3)$ are the corresponding mass eigenvalues.

We thus distinguish between mass states and flavour states, the flavour states being the eigenstates of the weak interactions, and the mass eigenstates corresponding to the physical particles that take part in strong and electromagnetic interactions. 

From experimental data\cite{PDG} we know that the weak mixing matrix $V_{CKM}=U_uU_d^{\dagger}\neq {\mathbf{I}}$ indicates that 
the up-sector and the down-sector have different mass bases, the mixing matrix bridging the mass bases of the two quark mass matrices.
\newline
It can be argued that flavour states merely exist in our fantasy, since they are not directly measurable. This line of thought is however defied by the neutrinos.
Whereas in the quark sector there is a sharp distinction between flavour states and mass states, in the lepton sector the situation is quite different. This is due to the fact that as far as we know, neutrino mass states never appear on the scene, in the sense of never taking part in interactions, but merely propagate in space. The neutrinos  
$\nu _{e}, \nu _{\mu }, \nu _{\tau }$ are flavour states, but we nonetheless perceive them as ``physical'', because they are the only neutrinos that ever appear in interactions, i.e. they are the only neutrinos that we ``see''.
In the lepton sector, 
the charged currents are thus interpreted as an interaction between the charged leptons $(e,\mu,\tau)$ and the neutrino flavour states $(\nu _{e}, \nu _{\mu }, \nu _{\tau })$ -- the charged leptons somehow perceived as being both flavour states and mass states.

\section{The constraint from CP-violation}
CP-violation is considered a fundamental property of nature.
If there had been only two generations, there would have been no CP-violation, but with three generations, there is a phase in the weak 3 $\times$ 3 mixing matrix $V_{\rm CKM}$ that cannot be removed by redefining the particle states, and this phase is 
the usual ``mathematical reason'' given for CP-violation. The strength of CP-violation in the quark sector is moreover uniquely determined by the Jarlskog invariant that gives a direct measure of weak CP-violation, 
\begin{equation}\label{eq:jarlskog}
J_{CP} = \frac{-i\det[M_u, M_d]}{2P_uP_d} 
\end{equation}
where $[M_u, M_d]$ is the commutator between the mass matrices, the denominator elements sre
\[
P_u = (m_u - m_c)(m_c - m_t)(m_t - m_u),\qquad P_d = (m_d - m_s)(m_s - m_b)(m_b - m_d),
\]
and $m_j$ are the quark mass eigenvalues. 
The mass matrices are taken to be hermitian (if we start with a non-hermitian ansatz, we can use $M_uM_u^{\dagger}$ and $M_dM_d^{\dagger}$ instead, and replace $P_{u,d}$ by $P'_u=(m_u^2 - m_c^2)(m_c^2 - m_t^2)(m_t^2 - m_u^2)$, and similarly for $P'_d$).
$J_{CP}$ is a dimensionless measurable, which according to the Particle Data Group~\cite{PDG},
has the numerical value $J_{CP} = (3.08 \pm 0.15) \times 10^{-5}$.
The connection between the weak mixing matrix and the Jarlskog invariant
can be expressed as
\begin{equation}
J_{CP} = \mathrm{Im}(V_{ij}\,V_{kl}\,V_{kj}^*\,V_{il}^*)
\end{equation}
where $V_{ij}$ are the matrix elements of the weak mixing matrix, and $i \neq k$, $j \neq l$.
\newline
This commutator does not measure a physical operation;
it measures the incompatibility between two mass matrices that share the same flavour space, and the normalisation by $P_u$, $P_d$ allows us to isolate $J_{CP}$ as a pure function of mixing angles. The constraint locks together the two charge sectors: we cannot change the up-quark mass matrix without adjusting the down-quark mass matrix.

\section{Democratic and circulant matrices}\label{seccir}
Mass matrices that satisfy all the measurable constraints \emph{do} exist, for example the Fritzsch texture\cite{Fr,fri}, that reproduces the quark masses and the
mixing matrix. 
The question we pursue here is sharper, not whether some ansatz works, but which structures are \emph{excluded}, and why. Our reference throughout is the democratic scheme~\cite{Koide,Fishbane}, a significant and influential framework in the search for the ``right'' matrices.
A democratic matrix has the form
\begin{equation}\label{m0}
M_D=C\begin{pmatrix}
 1 & 1 & 1\\
 1 & 1 & 1\\
 1 & 1 & 1
\end{pmatrix},
\end{equation}
with the mass spectrum $(0,0,3C)$.
The argument for this matrix is that at zeroth level, all the particles within a given charge sector are degenerate before the flavour symmetry is broken. The reasoning is that in the Standard Model all fermions get their masses from the Yukawa couplings by the Higgs mechanism, and since the couplings to the gauge bosons of the strong, weak and 
electromagnetic interactions are identical for all the fermions in a given charge sector, it seems like a natural assumption that they initially should also have identical Yukawa couplings. 
This is the ``democratic hypothesis'': that in the weak basis, the quark mass matrix for each charge sector has an initial, ``democratic'' form, like (\ref{m0}).

The democratic matrix is the most general $S_{3L}\times S_{3R}$-invariant matrix. It has rank one, with one heavy family and two massless. It is also an instance of a {\it circulant matrix}~\cite{li}, i.e.\ a matrix of the form 
\begin{equation}
M_{\rm circ}=\begin{pmatrix}
 c_0 & c_1 & c_2\\
 c_2 & c_0 & c_1\\
 c_1 & c_2 & c_0
\end{pmatrix}.
\end{equation}
In the discrete Fourier transform (DFT) basis, the basis vectors $f_j$ for a $3\times 3$ circulant matrix are the eigenvectors of any $3 \times 3$ circulant matrix, regardless of its entries, so in some sense all circulant matrices are one and the same. They all live in the same space, just with different eigenvalues painted on, with the diagonalizing matrix $F$:
\begin{equation}\label{Four}
F=\frac{1}{\sqrt{3}}\begin{pmatrix}
 1 & 1 & 1\\
 1 & \omega^2 & \omega\\
 1 & \omega & \omega^2
\end{pmatrix},\qquad \omega=e^{2\pi i/3},
\qquad F\,M\,F^{\dagger}=\mathrm{diag}(m_1,m_2,m_3).
\end{equation}
where $\omega$ is the primitive cube root of unity, 
$\omega=e^{2\pi i/3}$.
The eigenvectors and the diagonalizing matrix $F$ are always identical. Only the spectrum changes.
\newline
So it looks like circulant matrices are poor candidates for mass matrices, keeping in mind that
the physical purpose of a mass matrix is to encode the mass eigenvalues and the mixing (eigenvectors) simultaneously. 
For a circulant matrix, the eigenvalues however live in one world, and the eigenvectors in another, and they never communicate. So a circulant matrix is really only doing half the job of a mass matrix.

\section{Circulant mass matrices}
What happens with the Jarlskog invariant in a scenario with a circulant mass matrix?
\newline   
In section \ref{seccir} we saw that all circulant matrices share the same eigenvectors (in the discrete Fourier basis), so it is clear that the commutator of \textit{two} circulant matrices is identically zero. It is thus obvious that the quark mass matrices of the up- and down-sectors cannot both be circulant. But what happens when there is one circulant, and one non-circulant matrix?
Consider the circulant hermitian matrix
\begin{equation}\label{my}
M=\begin{pmatrix}
 A  & Z & Z^*\\
 Z^*  & A & Z\\
 Z  & Z^* & A\\
\end{pmatrix}
\end{equation}
where $Z=X+iY$ and $A, X, Y$ are real numbers.
We use the matrix invariants
\begin{align*}
&\mathrm{Tr}(M)=3A\\
  &e_2(M)=3A^2-3|Z|^2\\
  &\det(M)=A^3+Z^3+{Z^*}^ 3-3A|Z|^2=A^3+2X(X^2-3Y^2)-3A|Z|^2,\\
  & \text{and}\hspace{2mm} Z^3+{Z^*}^3=2X(X^2-3Y^2),\hspace{2mm} \text{to get}
\end{align*} 
\[ 
\begin{matrix}
A&=&[m_1+m_2+m_3]/3\\
X&=&[2m_1-m_2-m_3]/6\\
Y&=&\pm (m_3-m_2)/{2\sqrt{3}}\\
\end{matrix}
\qquad \text{and}\qquad 
\begin{matrix}
m_1&=&A+2X\\
m_2&=&A-X-\sqrt{3}Y\\
m_3&=&A-X+\sqrt{3}Y\\
\end{matrix}
\]
Now assume that the up-quark mass matrix is a circulant hermitian matrix. In order to secure that the Jarlskog invariant is non-zero, let the down-quark mass matrix be hermitian and non-circulant, for example the following up-quark matrix $M$ and a down-quark mass matrix $N$: 
\begin{equation}\label{cp}
M=\begin{pmatrix}
 A  & Z & Z^*\\
 Z^*  & A & Z\\
 Z  & Z^* & A\\
\end{pmatrix},
\hspace{2mm} N=\begin{pmatrix}
 L  & R & R\\
 R  & R & R\\
 R  & R & S\\
\end{pmatrix}
\end{equation}
with corresponding eigenvalues $(m_1,m_2,m_3)$ and $(n_1,n_2,n_3)$, 
and the Jarlskog invariant reads  
\[
J_{CP}=-i\det[M,N]/2P_uP_d=Y(R-L)(S-L)(S-R)(Y^2-3X^2)/P_uP_d
\]
where 
$P_u=(m_1-m_2)(m_2-m_3)(m_3-m_1)$, $P_d=(n_1-n_2)(n_2-n_3)(n_3-n_1)$.
To calculate the term $(Y^2-3X^2)/P_u$, we insert the expressions for the $M$ matrix elements $X=[2m_1-m_2-m_3]/6$ and $Y=(m_3-m_2)/2\sqrt{3}$, whereby the CP-measure reduces to
\[
J_{CP}=Y(R-L)(S-L)(S-R)(Y^2-3X^2)/P_uP_d=-\frac{1}{6\sqrt{3}}\frac{(R-L)(S-L)(S-R)}{P_d},
\]
which only contains matrix elements from the down-sector, with no up-quark elements present, so the up-sector and down-sector are completely decoupled. Note that $\frac{1}{6\sqrt{3}}$ is precisely the maximal possible $|J_{CP}|$, so with a circulant $M_u$,
$J_{CP}=J_{\max}\times(\text{down sector factor})$.

This is a general feature for a Jarlskog invariant if one of the mass matrices is circulant, since $F$ diagonalizes every circulant matrix, so for circulant $M_u$, we get $V_{CKM} = F^{\dagger} U_d^{\dagger}$, and $J_{CP}$, being a function of $V_{CKM}$, now depends only on the parameters of $M_d$, whatever $M_d$ is.
As for a diagonal $M_u$, the eigenvectors of a circulant matrix are independent of its entries, so the up-quark parameters cannot enter the mixing; the circulant texture is the non-trivial (non-diagonal) case where this happens.
\newline
$J_{CP}$ is by definition still a function of both sectors, but the up sector's contribution is just rigid, with no free parameters. Nothing in the definition of $J_{CP}$, or in the data, however requires the up-sector parameters to appear.
With a circulant $M_u$, we can always choose a complex $M_d$ whose eigenvectors give $U_d = V^\dagger F$, which reproduces the measured mixing matrix $V_{CKM}$ and $J_{CP}$ exactly.
Even so, the up-quark charge sector decouples from mixing and CP-violation entirely. This is not excluded, but it is a definite prediction, testable through the texture of $M_d$ or through mass--mixing relations. In the case of the matrix $N$ in (\ref{cp}) specifically, the prediction is fully determined (three parameters, three masses) and wrong: every $|V_{ij}| \approx 0.55 - 0.61$. We conclude that since the up-quark eigenvectors are frozen at $F$ the up masses can never take part in the mixing. Since we take CP-violation and mass–mixing correlations seriously, circulant quark mass matrices are strongly disfavoured.

\section{The Lepton sector}
We have seen that in the quark sector, an ansatz with a circulant mass matrix is disfavoured. 
For the leptons, the same structural argument still applies, but the situation is very different from the quarks. In the neutrino sector CP-violation is not established, and in the charged lepton sector, it is not even hinted at\cite{CPlepton}\cite{CPlep}. 
A circulant charged lepton matrix would fix its eigenvectors to the DFT basis, therefore mixing and CP-violation would all be attributed to the neutrino sector, which in view of the data on leptonic CP-violation, is not unnatural.
\newline 
The leptonic (Pontecorvo--Maki--Nakagawa--Sakata) mixing matrix $U_{PMNS}$\cite{neut,neut2} is very different from the quark mixing matrix $V_{CKM}$, and if neutrinos are Majorana particles, there are additional CP-violating phases that have no analog in the quark sector. These have a completely different mathematical structure, and would not be captured by a Jarlskog-like invariant.
A circulant charged-lepton mass matrix that sources its CP-violation entirely from the
neutrino sector thus remains viable in a way its quark analogue is not, and at present the
data neither confirm nor exclude it.

\section{The Koide relation}
In the quark mass sector we have few measurables to rely on: the mixing matrix $V_{CKM}$, the Jarlskog invariant, and the somewhat uncertain numerical mass values. Apart from the top mass, the charged-lepton masses are the most reliable, they do not live in the QCD vacuum.
\newline
In 1981 Yoshio Koide~\cite{koide,koide1,koide2} observed that the charged-lepton masses satisfy
\begin{equation}
Q=\frac{m_e+m_{\mu}+m_{\tau}}
{\bigl(\sqrt{m_e}+\sqrt{m_{\mu}}+\sqrt{m_{\tau}}\bigr)^2}\approx\frac{2}{3},
\end{equation}
a relation among three of the best-measured numbers in the mass sector, with
no reference to the neutrinos or to any mixing.

At the time, the relation held only approximately: with the tau mass then measured as
$m_\tau \approx 1784^{+3}_{-4}$~MeV, one had $Q\approx 0.6671$. Taken as exact,
however, the relation \emph{predicts} the tau mass from the precisely known
$m_e$ and $m_\mu$:
\[
Q=\tfrac{2}{3}
\quad\Longrightarrow\quad
m_\tau = 1776.97~\text{MeV},
\]
which is some $7$~MeV below the then-accepted value. A decade later the BES threshold
measurement~\cite{BES} shifted the world average of $m_{\tau}$ down to this value, within errors. 
With the current mass values~\cite{PDG2024,lepmas2},
\begin{align}\label{lmasses}
m_e &= 0.51099895000(15)~\text{MeV}\\
m_{\mu} &= 105.6583755(23)~\text{MeV}\nonumber\\
m_{\tau} &= 1776.93(9)~\text{MeV}\nonumber
\end{align}
where the digits in parentheses are the uncertainties in the last digits, one
finds
\[
Q = 0.66666446(508)
\]
The Koide relation was proposed when it disagreed with the data at 2$\sigma$, predicted the tau mass to five digits, and experiment moved to meet it.
The Koide relation holds to $10^{-5}$ for the pole masses; it is not exactly RG-invariant, but leptonic running is mild enough that the deviation is small (in the Standard Model $Q(\mu)$ drifts by only $\sim0.2\%$ by $M_Z$\cite{lepmas2}).
The stability of $Q(\mu)$ holds essentially because the lepton mass ratios are rather insensitive to radiative corrections. \newline
We consider a circulant hermitian matrix\cite{circl} 
\begin{equation}\label{ml}
M=\begin{pmatrix}
 A  & Z & Z^*\\
 Z^*  & A & Z\\
 Z  & Z^* & A\\
\end{pmatrix},
\end{equation}
with $Z$ complex and $A>0$ real, taking the eigenvalues of $M$ to be the
\emph{square roots} of the charged-lepton masses, i.e.
$(m_1,m_2,m_3)=(\sqrt{m_e},\sqrt{m_\mu},\sqrt{m_\tau})$, and assuming an exact Koide's ratio 
\[
Q=\frac{m_1^2+m_2^2+m_3^2}{(m_1+m_2+m_3)^2}
 =\frac{\mathrm{Tr}(M^2)}{(\mathrm{Tr}\,M)^2} = \frac{2}{3},
\]
The invariants now read
\[
\mathrm{Tr}(M)=3A,\qquad
e_2(M)=m_1m_2+m_1m_3+m_2m_3=3A^2-3|Z|^2,
\]
which together with $\mathrm{Tr}(M^2)=(\mathrm{Tr}\,M)^2-2e_2(M)$ gives
\[
\mathrm{Tr}(M^2)=9A^2-6\bigl(A^2-|Z|^2\bigr)=3A^2+6|Z|^2,
\]
so that
\[
Q=\frac{3A^2+6|Z|^2}{9A^2}=\frac{1}{3}+\frac{2|Z|^2}{3A^2}.
\]
So imposing the Koide value $Q=2/3$ fixes the single ratio
\[
\frac{1}{3}+\frac{2|Z|^2}{3A^2}=\frac{2}{3}
\quad\Longrightarrow\quad
2|Z|^2=A^2
\quad\Longrightarrow\quad
|Z|=\frac{A}{\sqrt{2}}.
\]
Note that the Koide condition $|Z| = A/\sqrt2$ is imposed at the physical mass scale, where $Q \approx 2/3$ is an empirical fact. 
It leaves only two free parameters, and any eigenvalue triple it generates satisfies $Q=2/3$ identically. 
Thus a hermitian circulant matrix of the form~(\ref{ml}) with $|Z|=A/\sqrt{2}$
yields a spectrum obeying the Koide relation. Since the square of a hermitian
circulant matrix is again hermitian and circulant, it is not implausible that the mass matrix for the charged leptons is circulant and hermitian.
The eigenvalues of the circulant matrix can be expressed as the solutions to a third degree equation:
\[
\lambda_j = A + 2|Z|\cos\!\Big(\alpha+\frac{2\pi j}{3}\Big),\qquad \alpha=\arg Z,\qquad j=0,1,2 
\]
where the trigonometric phase $\alpha$ is a genuine free parameter left completely unconstrained by the Koide relation $Q=2/3$; Koide fixes only the amplitude $|Z|/A$ of the cubic's root distribution, not its phase.

This ansatz stands on charged-lepton ground alone, and since there is no established CP-violation in the charged-lepton sector, there is nothing that forbids a circulant Koide matrix. It rests on three well-measured masses and one algebraic condition, and requires no input from the neutrino sector whatsoever.

\section{Interpreting the Koide relation}\label{sec:interp}
Let us take the Koide relation seriously, and see what it implies for a 3$\times$3 matrix $M$. 
\newline 
Any n$\times$n matrix $M$ can be split into a trace part and a traceless part,
\[
M = a \mathbf 1 + M_0
\]
where $a=Tr(M)/n$ and $Tr (M_0) = 0$.
In our case, the splitting gives $Tr(M^2)=3 a^2+Tr(M_0^2)$, because
\[
\mathrm{Tr}(M^2) = \mathrm{Tr}((a\mathbf{1}+M_0)(a\mathbf{1}+M_0))=
    \mathrm{Tr}(a^2\mathbf{1} + 2a\,M_0 + M_0^2 )= 3\,a^2 + 0 + \mathrm{Tr}(M_0^2).
\]
Inserted into the Koide relation:
\[ 
Q =  \frac{\mathrm{Tr}(M^2)}{(\mathrm{Tr}\,M)^2}=\frac{3 a^2+\mathrm{Tr}(M_0^2)}{(3a)^2}=\frac{2}{3}\qquad \Rightarrow \qquad \mathrm{Tr}(M_0^2) = 3 a^2,
\]
thus $\mathrm{Tr}(M_0^2) = \mathrm{Tr}\big((a \mathbf 1)^2\big)$, i.e. the traceless part and the identity part have equal norm (with the norm defined as the Hilbert--Schmidt norm, $\|M\|^2=\mathrm{Tr}(M^{\dagger}M)$). 
\newline
Now consider the vector of square-root masses,
\begin{equation}\label{vector}
v = (\sqrt{m_e},\sqrt{m_{\mu}},\sqrt{m_{\tau}})    
\end{equation}
which by permutations under $S_3$ is split into two irreducible parts, the singlet $(1,1,1)$, left invariant by all permutations, and the doublet $v_d$.
 The component of $v$ along the singlet $v_s$ is given by the mean value, $v_s=a(1,1,1)$, $a=Tr(M)/3$. The doublet is the plane orthogonal to $(1,1,1)$, which the permutations rotate and reflect among themselves (the standard representation of $S_3$). There the component of $v$ is 
\[
v_d=v-v_s=(\sqrt{m_e}-a,\sqrt{m_{\mu}}-a,\sqrt{m_{\tau}}-a),
\]
corresponding to the deviations from the mean, distinguishing the generations.
Since 
\[
|v_s|^2= |v_d|^2= 3 a^2 \;\; (\text{so } \textstyle\sum_i m_i = |v|^2 = 6a^2), \hspace{0.5cm} \text{we have}\hspace{5mm} \sum_i(\sqrt{m_i}-a)^2= 3a^2,
\] 
i.e. the part that distinguishes the generations is exactly as large as the part that treats them alike, so in the eigenvalue space 
the vector $(\sqrt{m_e},\sqrt{m_{\mu}},\sqrt{m_{\tau}})$ makes an angle of $45^\circ$ with $(1,1,1)$\cite{RF},
the angle $\theta$ between $v$ and $(1,1,1)$ given by 
\[
\cos \theta = \frac{v\cdot(1,1,1)}{\sqrt{3}\,|v|}=\frac{\sum_i \sqrt{m_i} }{\sqrt{3}\sqrt{\sum_i m_i}}=\frac{1}{\sqrt{2}}.
\]
Note that the Koide relation is a condition on the mass spectrum that tells nothing about the eigenvectors, so it does not indicate the ``right'' mass matrix. 
But that $v_s$ and $v_d$ have the same size, so that $v$ and $(1,1,1)$ make an angle $\pi/4$ in eigenvalue space, connects the Koide relation to the democratic picture.  

The interesting question is which textures make the Koide relation natural. In the case of circulant mass matrices, it fixes the amplitude, but not the phase of the (square root of the) mass values,
\[
\sqrt{m_j}=A\Big(1+\sqrt{2}\cos\big(\alpha+\frac{2\pi j}{3}\big)\Big)
\]
where $j=0,1,2$ and $\alpha$ sets the direction of the deviation vector $v_d$, i.e. how the deviation is shared out between the different generations.
To determine $\alpha$, we express $a=\mathrm{Tr}(M)/3$ as
\[
a=\frac{1}{3}\sum_{j=0}^2 \sqrt{m_j}=\frac{1}{3}[ 3A+ A\sqrt{2}\sum_{j=0}^2\cos(\alpha+\frac{2\pi j}{3})]
\]
and since $\sum_{j=0}^2\cos(\alpha+\frac{2\pi j}{3})=\cos\alpha-\cos\alpha=0$, we have $a=A$. Thus
\[
\sqrt{m_j} - a= \sqrt{2}A\cos(\alpha+\frac{2\pi j}{3})
\]
Now consider the ratio
\begin{equation}\label{R}
R=\frac{\sqrt{m_e} - a}{\sqrt{m_{\mu}} - a}=\frac{\sqrt{2}A\cos(\alpha+\frac{2\pi }{3})}{\sqrt{2}A\cos(\alpha+\frac{4\pi }{3})}=\frac{\cos(\alpha+\frac{2\pi }{3})}{\cos(\alpha+\frac{4\pi }{3})}=\frac{\cos\alpha+\sqrt{3}\sin\alpha}{\cos\alpha-\sqrt{3}\sin\alpha}=\frac{1+\sqrt{3}\tan\alpha}{1-\sqrt{3}\tan\alpha}
\end{equation}
\[
 \Rightarrow 
\tan\alpha=\frac{R-1}{\sqrt{3}(R+1)}
\]
Inserting numerical mass values from (\ref{lmasses}) into (\ref{R}) gives 
\[
 \tan\alpha = 0.2259566, \qquad \Rightarrow \alpha=12.73254^\circ=0.2222248 \hspace{2mm}\text{rad},
\]
which in principle reduces (\ref{ml}) to a one-parameter matrix.

\section{A circulant mass matrix for the charged leptons}
If we take the idea of the charged-lepton mass matrix being circulant seriously, CP-violation and mixing would be shipped over to the neutrino sector. It makes sense to examine the possible forms of the respective mass matrices,
where the charged-lepton mass matrix would be the matrix (\ref{ml}) squared, i.e. 
\begin{equation}\label{andrapotens}
M_L=\begin{pmatrix}
 A  & Z & Z^*\\
 Z^*  & A & Z\\
 Z  & Z^* & A\\
\end{pmatrix}^2=
\begin{pmatrix}
A^2+2|Z|^2 & 2AZ+Z^{*2} & 2AZ^*+Z^{2}\\[3pt]
2AZ^*+Z^{2} & A^2+2|Z|^2 & 2AZ+Z^{*2}\\[3pt]
2AZ+Z^{*2} & 2AZ^*+Z^{2} & A^2+2|Z|^2
\end{pmatrix},
\end{equation}
and with $A=\frac{1}{3}(\sqrt{m_e}+\sqrt{m_{\mu}}+\sqrt{m_{\tau}})=17.715838\,\sqrt{\mathrm{MeV}}$, $|Z|=A/\sqrt{2}= 12.5269895\,\sqrt{\mathrm{MeV}}$, $Z=|Z|e^{i\alpha}$ and $\alpha=0.2222248$, we get
\begin{equation}\label{Lep}
M_L
=575.4153\ \times
\begin{pmatrix}
1.0909 & e^{i\beta} & e^{-i\beta}\\
e^{-i\beta} & 1.0909 & e^{i\beta}\\
e^{i\beta} & e^{-i\beta} & 1.0909
\end{pmatrix} \text{MeV},
\qquad \beta\simeq 0.05278 
\end{equation}
The corresponding eigenvalues $(m_1,m_2,m_3) = (0.5092, 105.6666, 1776.9299)$~MeV are not exactly the experimental values of the charged lepton masses (\ref{lmasses}), since the smallest masses (specifically the electron mass) are very sensitive to the decimals of the matrix elements and $\beta$.
Imposing the Koide relation exactly and taking the precisely known $m_e$ and
$m_\mu$ as input fixes the third mass,
\[
m_\tau^{\rm Koide}=1776.969~\text{MeV},
\]
which is $0.4\sigma$ from the measured value $m_\tau=1776.93(9)$~MeV.
The parameters of (\ref{ml}) are then
$A=\tfrac13(\sqrt{m_e}+\sqrt{m_\mu}+\sqrt{m_\tau})=17.715993\,\sqrt{\mathrm{MeV}}$,
$|Z|=A/\sqrt2=12.527099\,\sqrt{\mathrm{MeV}}$, $Z=|Z|e^{i\alpha}$ with
$\alpha=0.2222221$, and the charged-lepton mass matrix becomes
\begin{equation}\label{Lep1}
M_L=575.42923\times
\begin{pmatrix}
1.0908601 & e^{i\beta} & e^{-i\beta}\\
e^{-i\beta} & 1.0908601 & e^{i\beta}\\
e^{i\beta} & e^{-i\beta} & 1.0908601
\end{pmatrix}\text{MeV},
\qquad \beta=0.0527737,
\end{equation}
with eigenvalues $(m_e,m_\mu,m_\tau)=(0.5109990,\ 105.65838,\ 1776.9690)$~MeV.
\newline
With this mass matrix for the charged leptons, we want to find a plausible mass matrix for the neutrinos, to get an idea what it can look like.  
The lepton mass matrices are diagonalized by the unitary matrices $U_\ell$ and $U_{\nu}$,
\begin{equation}
U_\ell\,M_\ell\,U_\ell^\dagger=\mathrm{diag}(m_e,m_\mu,m_\tau),\qquad
U_\nu\,M_\nu\,U_\nu^\dagger=\mathrm{diag}(m_1,m_2,m_3).
\end{equation}
where $(m_e,m_\mu,m_\tau)$ and $(m_1,m_2,m_3)$ are the mass states of the charged leptons and the neutrinos, respectively. Note that the neutrinos are taken to be Dirac neutrinos. 
For Majorana neutrinos the extra phases are covered by known weak-basis invariants\cite{CPlepton}.
The neutrinos we ``see'' in weak interactions are the flavour states, defined as
\begin{equation}\label{ud}
\begin{pmatrix}
 \nu_e \\  
\nu_{\mu} \\  
 \nu_{\tau} \\  
\end{pmatrix}=
\begin{pmatrix}
 U_{e1}  & U_{e2}  & U_{e3}  \\
 U_{\mu 1}  & U_{\mu 2}  & U_{\mu 3}  \\
 U_{\tau 1}  & U_{\tau 2}  & U_{\tau 3}  \\
\end{pmatrix}
\begin{pmatrix}
 \nu_1 \\  
\nu_2 \\  
 \nu_3 \\  
\end{pmatrix}
\end{equation}
where $\nu_{\alpha}$, $\alpha = e, \mu, \tau$ 
and $\nu_i$, $i=1,2,3$ are the flavour states and mass states, respectively. In analogy with the quark mixing matrix $V_{CKM}$, we define $U_{PMNS}=U_{\ell}U_{\nu}^{\dagger}$.   
The mixing matrix $V_{CKM}$ is interpreted as ``bridging'' the mass bases for the two sectors. In flavour space, the up-quark mass matrix lives side by side with down-quark mass matrix, while the mass states live in two different (mass) bases:\begin{figure}[h]
    \begin{center}
    \includegraphics[scale=0.50]{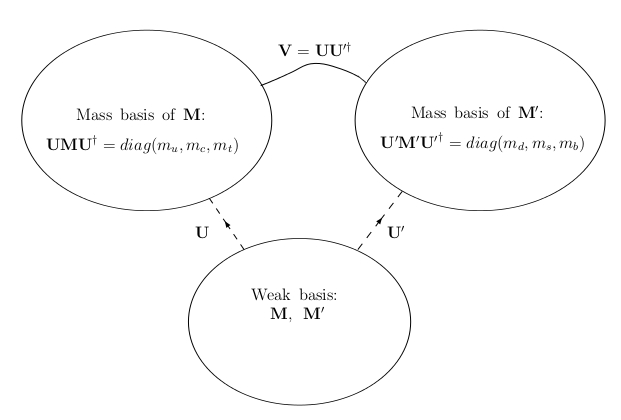}
\caption{The mixing matrix $V_{CKM}$ bridging the mass bases of the up-quarks and the down-quarks, where $M$ and $M'$ are the mass matrices of the up- and down-sectors in their common flavour basis}
    \end{center}
    \end{figure}
From the mass basis of the up-quarks, we go to the mass basis of the down-quarks via $U'MU'^{\dagger}$ = $U'U^{\dagger}diag(m_u,m_c,m_t)UU'^{\dagger}=V^{\dagger}diag(m_u,m_c,m_t)V$.
In the flavour basis the mass matrices are tilted relative to each other, reflected in the fact that $V_{CKM}\neq \bf 1$, but the diagonal entries of $V_{CKM}$ are close to 1, so down-type quarks mostly couple to their corresponding up-type counterparts: mixing is hierarchical and relatively small.

In the case of the leptons, the situation is quite different. The PMNS-matrix is the mathematical object connecting the neutrino flavor states $(\nu_e, \nu_{\mu}, \nu_{\tau})$ to the neutrino mass states (which determine how neutrinos travel through space).
$U_{PMNS}$ contains three mixing angles and one CP-violating phase, these are the four parameters that govern every neutrino oscillation experiment. Here mixing is large, for atmospheric neutrinos mixing angles are near maximal, meaning that a particle's flavor state is a nearly equal quantum mixture (or superposition) of different mass states, unlike the quark situation, where the strongest mixing is with a family partner.

Using $U_{\rm PMNS}$ in the standard parametrization (strictly Dirac, no Majorana phases)
\begin{equation}\label{PMNS}
U_{\rm PMNS} = \begin{pmatrix} c_{12}c_{13} & s_{12}c_{13} & s_{13}e^{-i\delta} \\ -s_{12}c_{23} - c_{12}s_{23}s_{13}e^{i\delta} & c_{12}c_{23} - s_{12}s_{23}s_{13}e^{i\delta} & s_{23}c_{13} \\ s_{12}s_{23} - c_{12}c_{23}s_{13}e^{i\delta} & -c_{12}s_{23} - s_{12}c_{23}s_{13}e^{i\delta} & c_{23}c_{13} \end{pmatrix}
\end{equation}
with 
\[
\theta_{12}=33.68^\circ,\quad \theta_{23}=43.3^\circ,\quad \theta_{13}=8.56^\circ,\quad
\delta_{CP}=212^\circ,
\]
\[
\Delta m^2_{21}=7.49\times10^{-5}\,\mathrm{eV}^2,\quad
\Delta m^2_{3\ell}=+2.513\times10^{-3}\,\mathrm{eV}^2 .
\]
we get the numerical matrix
\begin{equation}\label{PS}
U_{PMNS}\simeq
\begin{pmatrix}
0.8229 & 0.5484 & 0.1488\,e^{-3.7001\,i}\\
0.3346\,e^{3.0067\,i} & 0.6543\,e^{0.0459\,i} & 0.6782\\
0.4593\,e^{0.1043\,i} & 0.5208\,e^{3.0805\,i} & 0.7197
\end{pmatrix}
\end{equation} 
where the phase of $U_{13}$ equals $-\delta_{CP}=-212^\circ=-3.7001$~rad, and
$U_{PMNS}^{-1}=U_{PMNS}^\dagger$.
We are looking for a possible form for a neutrino mass matrix, and 
choose normal ordering (similar hierarchical structure as the other fermion masses) with the lightest neutrino nearly massless.
For normal ordering with the DESI bound, $0 \le m_1 \lesssim 0.004$~eV, so the choice
 $m_1 = 0.002$~eV sits in the middle of the allowed range. Using $\Delta m^2_{21} \approx 7.49 \times 10^{-5}\,\mathrm{eV}^2$ and
$\Delta m^2_{31} \approx 2.513 \times 10^{-3}\,\mathrm{eV}^2$~\cite{neut},
we take as neutrino mass values $(0.002,\, 0.00888,\, 0.05017)$~eV, $\sum m_{\nu}=0.0611$~eV, compatible with the DESI DR2 + CMB bound $\sum m_{\nu} < 0.0642$~eV (95\%) in $\Lambda$CDM~\cite{DESI}. 
The circulant charged lepton matrix (\ref{andrapotens}) is diagonalized by
\begin{equation}\label{cl}
U_\ell=\frac{1}{\sqrt{3}}\begin{pmatrix}
 1 & \omega^2 & \omega\\
 1 & \omega & \omega^2\\
 1 & 1 & 1
\end{pmatrix},\qquad \omega=e^{2\pi i/3},\qquad
U_\ell M_L U_\ell^{\dagger}=\mathrm{diag}(m_e,m_\mu,m_\tau).
\end{equation}
With the numerical $U_{PMNS}$ in the parametrization (\ref{PS}) we get
\begin{equation}
U_\nu=U_{PMNS}^\dagger U_\ell\simeq
\begin{pmatrix}
0.5500\,e^{-0.0976\,i} & 0.6092\,e^{-1.3315\,i} & 0.5713\,e^{1.3960\,i}\\
0.3955\,e^{-0.0904\,i} & 0.6335\,e^{3.0738\,i} & 0.6650\,e^{-3.0477\,i}\\
0.7356\,e^{-0.0619\,i} & 0.4770\,e^{1.0992\,i} & 0.4810\,e^{-0.9090\,i}
\end{pmatrix},
\end{equation}
and with $diag_{\nu}=(0.002,\,0.00888,\,0.05017)$~eV, the neutrino mass matrix reads
{\small
\begin{equation}\label{secondneutrino}
M_\nu=U_\nu^\dagger diag_\nu U_\nu\simeq
9.718\times
\begin{pmatrix}
2.9985 & 1.6728\,e^{1.2576\,i} & 1.6658\,e^{-0.9431\,i}\\
1.6728\,e^{-1.2576\,i} & 1.6180 & e^{-1.7593\,i}\\
1.6658\,e^{0.9431\,i} & e^{1.7593\,i} & 1.6656
\end{pmatrix}\times10^{-3}~\text{eV}
\end{equation}}
$M_\nu$ is hermitian, with $\operatorname{tr}M_\nu=61.05\times10^{-3}$~eV $=\sum m_\nu$.
The DFT matrix $F$ spreads the weight over all entries, with the largest element in the $ee$ position.
Two of the matrix elements look almost too neat: the $ee$ entry is 2.9985 $\approx$ 3, and the $\mu\mu$ entry is 1.6180, the golden ratio to four digits. 
These values are not fixed by the structure; they depend on the benchmark choice of $m_1$, on the poorly known $\delta_{CP}$, and on the phase convention for $U_{PMNS}$ (here the standard parametrisation). It is nevertheless amusing that both occur at practically the same value of $m_1$, close to the benchmark. If the golden ratio in $M_{\mu\mu}/|M_{\mu\tau}|$ were taken seriously, it would ``predict'' $m_1\simeq 0.0020$~eV.

\section{A non-circulant Koide matrix}
We investigate a matrix for the charged leptons that is not circulant, still taking the Koide relation seriously, letting the mass matrix for the square roots of the charged lepton masses to be of the following form 
\begin{equation}
M_{\surd}=\begin{pmatrix}
 K & A+iX & B\\
 A-iX & K & A-iX\\
 B & A+iX & K
\end{pmatrix}
\end{equation}
where
\[
m_1=K-B, m_{2,3}=\frac{1}{2}(2K+B\pm \sqrt{B^2+8A^2+8X^2})
\]
and the Koide constraint gives $B^2=(3K^2-4(A^2+X^2))/2$.  
Moreover,
$$K=\frac{m_1+m_2+m_3}{3}$$
$$B=\frac{m_2+m_3-2m_1}{3}$$
$$A=\sqrt{\frac{(m_1-2m_2+m_3)(2m_3-m_1-m_2)}{18}}\;\cos\varphi$$
$$X=\sqrt{\frac{(m_1-2m_2+m_3)(2m_3-m_1-m_2)}{18}}\;\sin\varphi,$$
where $\varphi = \arctan(X/A)$ is a free parameter.
Squaring this matrix we get the final mass matrix,
\begin{equation}\label{MK}
M_l=\begin{pmatrix}
 K^{2}+B^{2}+|W|^{2} & (2K+B)\,W & 2KB+|W|^{2}\\[1mm]
 (2K+B)\,W^* & K^{2}+2|W|^{2} & (2K+B)\,W^*\\[1mm]
 2KB+|W|^{2} & (2K+B)\,W & K^{2}+B^{2}+|W|^{2}
\end{pmatrix},
\end{equation}
where $W=A+iX$, $|W|^2=A^2+X^2$.
We see that it displays the same texture as $M_{\surd}$, with
\begin{equation}
A+iX \rightarrow (2K+B)W,\qquad
B \rightarrow 2KB+|W|^{2},
\end{equation}
except that the diagonal is no longer degenerate: the entries
$M_{11}=M_{33}=K^{2}+B^{2}+|W|^{2}$ and
$M_{22}=K^{2}+2|W|^{2}$ differ by
$M_{11}-M_{22}=B^{2}-|W|^{2}$
so the texture family is closed under squaring only up to this splitting
of the diagonal. 

In the present case, with a regular (non-circulant) mass matrix for the charged lepton sector, the mixing matrix $U_{PMNS}=U_{\ell}\,U_{\nu}^{\dagger}$ bridges the mass bases of the
charged leptons and the neutrinos. 
We calculate the unitary matrix $U_{\ell}$ that diagonalizes $M_l$ in (\ref{MK}) as 
\begin{equation}
U_{\ell}=\begin{pmatrix}
 \frac{1}{\sqrt{2}} & 0 & -\frac{1}{\sqrt{2}}\\[1.5mm]
 -\frac{\sin\theta}{\sqrt{2}} & \cos\theta\, e^{i\varphi} & -\frac{\sin\theta}{\sqrt{2}}\\[1.5mm]
 \frac{\cos\theta}{\sqrt{2}} & \sin\theta\, e^{i\varphi} & \frac{\cos\theta}{\sqrt{2}}
\end{pmatrix}=
\begin{pmatrix}
 0.707107 & 0 & -0.707107\\
 -0.341531 & 0.875622\, e^{i\varphi} & -0.341531\\
 0.619158 & 0.482997\, e^{i\varphi} & 0.619158
\end{pmatrix}
\end{equation}
where the rows correspond to the mass states $(e,\mu,\tau)$.
The mixing angle $\theta=28.88^{\circ}$ is fixed by the charged lepton masses, and inserting numerical values from (\ref{lmasses}),
with $\cos\theta=0.875622$, $\sin\theta=0.482997$, we get the numerical expression for $U_l$.
\newline 
Again using 
the numerical matrix (\ref{PS}) for $U_{\rm PMNS}$, we derive 
\begin{equation}
U_{\nu}=U_{\rm PMNS}^{\dagger}\,U_{\ell}\simeq
\begin{pmatrix}
0.9781\,e^{-0.0145\,i} & -0.0936\,e^{0.7310\,i}\,e^{i\varphi} & -0.1863\,e^{0.0763\,i}\\
-0.1576\,e^{0.0597\,i} & 0.3239\,e^{-0.1288\,i}\,e^{i\varphi} & -0.9329\,e^{0.0101\,i}\\
0.1367\,e^{-0.4205\,i} & 0.9415\,e^{i\varphi} & 0.3083\,e^{0.1820\,i}
\end{pmatrix}
\end{equation}
so that the free phase $\varphi$ only rephases the second column.
We now calculate the neutrino matrix, with the same neutrino mass values $D_\nu$ as before,
in units of $10^{-3}$~eV, with the same free phase $\varphi$ as in $U_\nu$,
\[
M_\nu=U_\nu^\dagger\,D_\nu\,U_\nu\simeq
\]
\begin{equation} 
\simeq2.8991\times
\begin{pmatrix}
1.0591 & 2.0394\,e^{i(0.4543+\varphi)} & e^{0.3888\,i}\\
2.0394\,e^{-i(0.4543+\varphi)} & 15.666 & 4.1062\,e^{i(0.1893-\varphi)}\\
e^{-0.3888\,i} & 4.1062\,e^{-i(0.1893-\varphi)} & 4.3346
\end{pmatrix}\times10^{-3}\ \text{eV},
\end{equation} 
which is hermitian, with $\operatorname{tr}M_\nu=61.05\times10^{-3}$~eV $=\sum m_\nu$, and 
the free phase $\varphi$ enters only as a rephasing of the second (flavour-$\mu$) row and column.
\newline 

\section{Does the Koide relation have a physical underpinning, or is it just coincidence?}
Consider the vector (\ref{vector}), $v = (\sqrt{m_e},\sqrt{m_{\mu}},\sqrt{m_{\tau}})$, 
and
\[
{\bf{N}}=
\begin{pmatrix}
1 & 1 & 1\\
1 & 1 & 1\\
1 & 1 & 1\\
\end{pmatrix}
\]    
We have that $v{\bf{N}}v^{T}=(\sum_j\sqrt{m_j})^2$, thus the Koide relation
\[
Q=\frac{\sum_j m_j}{(\sum_j\sqrt{m_j})^2} = 2/3
\]
can be written
\[
v({\bf{1}}-\frac{2}{3}{\bf{N}})v^{T}=0
\]    
The matrix $\mathcal{N}={\bf{1}}-\frac{2}{3}{\bf{N}}$ has eigenvalues $(-1,1,1)$, and
\[
\mathcal{N}\begin{pmatrix}
1 \\
1 \\
1 \\
\end{pmatrix}= -1 \begin{pmatrix}
1 \\
1 \\
1 \\
\end{pmatrix} \hspace{3mm} \text{while}\hspace{3mm} \mathcal{N}\begin{pmatrix}
1 \\
-1 \\ 
0 \\
\end{pmatrix} = 1  \begin{pmatrix}
1 \\
-1 \\
0 \\
\end{pmatrix}   
\]
so the eigenvalue $-1$ is on $(1,1,1)$, and the other two eigenvalues $(1,1)$ correspond to the two orthogonal directions. 
Choosing an orthonormal basis
\[
e_0=\frac{1}{\sqrt{3}}(1,1,1), \hspace{3mm}e_1=\frac{1}{\sqrt{2}}(1,-1,0)   \hspace{3mm}e_2=\frac{1}{\sqrt{6}}(1,1,-2),
\]
we express $v$ as $v=v^{(0)} e_0+v^{(1)} e_1+v^{(2)} e_2$.
In this basis, 
\[
\zeta = diag(-1,1,1), \qquad v\zeta v^T = -(v^{(0)})^2 +(v^{(1)})^2 +(v^{(2)})^2
\]
This is the Minkowski metric for (2+1)-dimensional spacetime, with one ``time'' direction ($e_0$ corresponding to the $S_3$ singlet, unchanged under permutations of the generations) and two ``space'' directions, corresponding to $e_1$ and $e_2$ that span the ``space'' plane (corresponding to the $S_3$ doublet).
The components read
\[
v^{(0)} = \frac{\sqrt{m_1}+\sqrt{m_2}+\sqrt{m_3}}{\sqrt{3}}=\sqrt{3}a \qquad 
(v^{(1)})^2 +(v^{(2)})^2 = \sum_j (\sqrt{m_j} -a)^2
\]
where $a=Tr(M)/3$.
The ``time'' coordinate measures the common (democratic) part of the spectrum; the ``spatial'' distance from the time axis measures how much the generations differ.
In these coordinates, the Koide relation is
\[
(v^{(1)})^2 +(v^{(2)})^2 = (v^{(0)})^2 
\]
which is a light-cone equation: $v$ is a null vector, i.e. lightlike.
With the measured mass values,
\[
\frac{(v^{(1)})^2 +(v^{(2)})^2}{(v^{(0)})^2} = 0.999993
\]
Whether or not we see the Koide relation as physically meaningful, it is interesting that $Q$ lies in the middle between $Q=1/3$ and $Q=1$, where $Q=1/3$ corresponds to degenerate masses, $v$ is along the time axis, and $(v^{(1)},v^{(2)})=0$. 
$Q=1$ corresponds to the democratic case with one non-zero eigenvalue, $v$ parallel to $(0,0,1)$, and $(v^{(1)})^2 +(v^{(2)})^2=2(v^{(0)})^2$.
The Koide case, $Q=2/3$, is very close to the measured value, and puts the Koide spectrum on the ``light cone'' in the middle of the two extremes.
\newline
On this ``light cone'', the ``spatial'' part is fixed by $v^{(0)}$, and only its direction is free
\[
(v^{(1)},v^{(2)})=v^{(0)}(\cos\phi,\sin\phi)
\] 
Relating this to the parametrization
\[
\sqrt{m_j}=a\Big(1+\sqrt{2}\cos\big(\alpha+\frac{2\pi j}{3}\big)\Big); \qquad \sum_j (\sqrt{m_j} -a)^2=3a^2=(v^{(0)})^2
\] 
the phase $\alpha$ is the azimuth $\phi$, up to a constant offset fixed by the choice of $e_1,e_2$. So the Koide relation decides the opening angle of the ``light cone'', and $\alpha$ decides which direction the lepton spectrum points.

The transformations that preserve $\zeta$ form the ``Lorentz group'' $SO(2, 1)$. They map null vectors to null vectors, and act transitively on the future light cone: any Koide spectrum can be transformed into any other by a rotation in the doublet plane (changing $\alpha$) combined with a ``boost''. The $S_3$ permutations act on the doublet plane as the symmetries of an equilateral triangle (rotations by $2\pi/3$ and three reflections), a discrete subgroup of the full Lorentz group $O(2, 1)$. (This spacetime is of course not actual spacetime, but a geometric bookkeeping device in the space of spectra, and $SO(2, 1)$ is not (as far as is known) a physical symmetry of the mass matrix). 
\newline
Our point here is that a null condition is a familiar kind of constraint, which in physics often arises from structure rather than tuning.

\subsection{Structure and tuning}
General (non-pure) spinors do not map to a single null vector, and not every null vector corresponds to a spinor. But in 4D Minkowski spacetime (and complexified 3D Euclidean space), every null vector corresponds to a spinor, up to a phase factor, and in (2+1) dimensions, every null vector corresponds to a pure spinor (up to a sign/phase). One can therefore say that in 2+1 space, a null vector is ``natural'' when it is the square of a spinor. 
In 2+1 Minkowski spacetime $\mathbb{R}^{2,1}$, the spinor representation is 2-dimensional (either a 2-component real Majorana spinor or a 2-component complex Dirac spinor). Because the spinor space has minimal dimension, there are no non-trivial purity constraints: every non-zero spinor is pure.
For a single real two-component spinor 
\[\chi = 
\begin{pmatrix}
\chi_1\\
\chi_2\\
\end{pmatrix},
\]
a bilinear is a quadratic expression $\chi^T M \chi = M_{ab} \chi_a \chi_b$ built from $\chi$ with itself, and which combinations are nonzero depends on whether the components commute or anticommute.
In 2 + 1 dimensions, every bilinear of a single real two-component spinor is automatically null. For the circulant matrix this means that we can take any complex number $w$ and set 
\[
A=|w|^2 \qquad Z=\frac{w^2}{\sqrt{2}},
\]
then $|Z|=A/\sqrt{2}$ for every $w$, i.e.\ the Koide relation holds identically, with no tuning. The Koide spectrum is then parametrized by two real parameters, the scale $|w|^2$ and the phase $\alpha= 2\arg w$.

The texture of the matrix (\ref{MK}) is the same one dimension up: $3K^2 = 2B^2 + 4|W|^2$ is a null cone in 3+1 dimensions,
\[
(\sqrt{3}K)^2 = (\sqrt{2}B)^2 + (2A)^2 +(2X)^2,
\] 
and null vectors in 3+1 dimensions are exactly the bilinears $\xi^{\dagger}\sigma^{\mu}\xi$ of a two-component complex spinor: 4 real parameters minus an irrelevant overall phase gives 3, the number of free parameters of the texture once the Koide relation is imposed.

Null vectors admit a spinor parametrisation only in 2+1, 3+1, 5+1 and 9+1 dimensions.   
This would restrict which textures can carry the Koide relation ``naturally'': those with 2, 3, 5 or 9 real off-diagonal parameters.
\newline
So one may speculate that the Koide relation follows from structure rather than tuning when the entries of the square-root mass matrix are bilinears of a smaller underlying object (a spinor), whose norm sets the diagonal and whose ``square'' sets the off-diagonal entries; the singlet and non-singlet parts then automatically carry equal weight.

\section{Conclusions}
The Standard Model is flooded with free parameters, mostly from the Yukawa sector. In this ocean of parameters, we have to rely on the measurables like the weak mixing matrix and the Jarlskog invariant.  
They provide a powerful constraint on the structure of quark mass matrices, and a viable ansatz must provide explicit matrices for both charge sectors
that simultaneously reproduce six quark masses, nine CKM matrix elements, and $J_{CP}$.

The Jarlskog invariant emphasizes the interdependence of the two quark sectors: the structure of one matrix dictates the structure of its partner.
Within this framework, using a concrete ansatz for the quark mass matrices, we found that if one of the mass matrices is circulant, the two charge sectors decouple. A circulant quark mass matrix, although not ruled out by data, is therefore strongly disfavoured under the working hypothesis that mixing correlates with both mass spectra.

Conversely, in the charged lepton sector it is precisely a circulant matrix that can reproduce the Koide relation, and since there is no evidence of CP-violation in this sector, it is reasonable to assume that the mass matrix for the charged leptons could be circulant. 

That would imply that the charged lepton sector and the neutral lepton sector are decoupled from each other, unlike the quarks, whose masses are interwoven, depending on each other, as illustrated both by the Jarlskog invariant and the weak mixing matrix $V_{CKM}$. So the quark sector and the lepton sector are maybe more different than expected.


\begin{thebibliography}{99}

\bibitem{KM}
M.~Kobayashi and T.~Maskawa,
``CP-Violation in the Renormalizable Theory of Weak Interaction'',
Prog.\ Theor.\ Phys.\ \textbf{49} (1973) 652.


\bibitem{Jarlskog}
C.~Jarlskog,
``Commutator of the Quark Mass Matrices in the Standard Electroweak Model
and a Measure of Maximal CP Nonconservation'',
Phys.\ Rev.\ Lett.\ \textbf{55} (1985) 1039.

\bibitem{Fr}
H.~Fritzsch, Phys. Lett. B 70, 436 (1977), Phys. Lett. B 73, 317 (1978)

\bibitem{fri}
H.~Fritzsch, Z.-z.~Xing and D.~Zhang,
``The breaking of flavor democracy in the quark sector'',
arXiv:1705.01391 (2017).

\bibitem{Koide}
Y.~Koide,
``Charged lepton mass matrix with democratic family mixing'',
Z.\ Phys.\ C~\textbf{45} (1989) 39.

\bibitem{Fishbane}
P.~M.~Fishbane and P.~Kaus,
``Nearly democratic mass matrices and flavor mixing'',
Phys.\ Rev.\ D~\textbf{49} (1994) 4780.

\bibitem{PDG}
A.~Ceccucci, Z.~Ligeti and Y.~Sakai (Particle Data Group),
``CKM Quark-Mixing Matrix'',
https://pdg.lbl.gov/2022/reviews/rpp2022-rev-ckm-matrix.pdf.


\bibitem{li} Philip J. Davis, ``Circulant Matrices'', John Wiley \& Sons (1979).

\bibitem{CPlepton} G. C. Branco, R. Gonzalez Felipe, F. R. Joaquim, ``Leptonic CP violation'',  	arXiv:1111.5332v2 [hep-ph]

\bibitem{CPlep}Boris Kayser, ``The search for leptonic CP violation'', https://cerncourier.com/a/the-search-for-leptonic-cp-violation/


\bibitem{neut}
Esteban, Gonzalez-Garcia, Maltoni, Martinez-Soler, Pinheiro, Schwetz,``NuFit-6.0: updated global analysis of three-flavor neutrino oscillations'', JHEP 12 (2024) 216, arXiv:2410.05380.

\bibitem{neut2}
M.~C.~Gonzalez-Garcia and M.~Yokoyama (Particle Data Group), ``PDG review Neutrino Masses, Mixing, and Oscillations'' 
  
\bibitem{koide} Koide, Y. (2019), ``Fermion-boson two-body model of quarks and leptons and Cabibbo mixing'', Lett. Nuovo Cim. 34 (1982) 201–205; ``What Physics Does The Charged Lepton Mass Relation Tell Us?'', arxiv.org/abs/1809.00425

\bibitem{koide1}
Y.~Koide,
``New view of quark and lepton mass hierarchy'',
Phys. Rev. D 28 (1983) 252–254




\bibitem{koide2}
Y.~Koide,
``A fermion--boson composite model of quarks and leptons'',
Phys.\ Lett.\ B \textbf{120} (1983) 161.



\bibitem{BES}
J.~Z.~Bai \emph{et al.}\ (BES Collaboration),
``Measurement of the mass of the tau lepton'',
Phys.\ Rev.\ Lett.\ \textbf{69} (1992) 3021.


\bibitem{PDG2024}
S.~Navas \emph{et al.}\ (Particle Data Group),
Phys.\ Rev.\ D~\textbf{110} (2024) 030001;\\ 
\texttt{https://pdg.lbl.gov/2025/tables/contents\_tables.html}.

\bibitem{lepmas2} Xing and Zhang, ``On the Koide-like Relations for the Running Masses of Charged Leptons, Neutrinos and Quarks'', arXiv:hep-ph/0602134 (2006).


\bibitem{circl} Y. Koide, "Quark and lepton mass matrices with a cyclic permutation invariant form," hep-ph/0005137 (2000).

\bibitem{RF}
R. Foot, ``A note on Koide's lepton mass relation'',
 	arXiv:hep-ph/9402242 (1994).

\bibitem{DESI}
W.~Elbers \emph{et al.}\ (DESI Collaboration),
``Constraints on neutrino physics from DESI DR2 BAO and DR1 full shape'',
Phys.\ Rev.\ D~\textbf{112} (2025) 083513, arXiv:2503.14744.

\bibitem{Kleppe2025}
A.~Kleppe,
``On CP-violation and quark masses: reducing the number of free parameters'',
arXiv:2508.11081 [hep-ph] (2025),
Proceedings of the 28th Workshop \emph{What Comes Beyond the Standard Models}, Vol.~26.

\end{thebibliography}
\end{document}